\documentclass{aa}
\usepackage{graphicx}
\usepackage{amsmath}
\usepackage{txfonts}
\usepackage{url}
\newcommand{\ptab}{\textsc{PTABlox}}
\newcommand{\tnest}{\textsc{TempoNest}}
\newcommand{\ent}{\textsc{Enterprise}}

\begin{document}
\title{PTABlox: joint Bayesian inference of pulsar timing and noise parameters using a delayed acceptance architecture.}
\titlerunning{PTABlox}
\authorrunning{G. M. Shaifullah}
\author{Golam M. Shaifullah\inst{1,2,3}\corrauth{golam.shaifullah@unimib.it}}
\institute{Dipartimento di Fisica ``G. Occhialini'', Universit\'a degli Studi di Milano-Bicocca, Piazza della Scienza 3, 20126 Milano, Italy
\and INAF - Osservatorio Astronomico di Cagliari, via della Scienza 5, 09047 Selargius (CA), Italy
\and INFN, Sezione di Milano-Bicocca, Piazza della Scienza 3, 20126 Milano, Italy}
\date{}
\abstract
{Slow variations in pulse arrival times can arise from spin evolution
 or time-correlated noise. Fitting both jointly propagates noise
 uncertainty into the timing estimates, but recalculating the residuals
 for a non-linear timing model is costly.}
{\ptab{} is designed to obtain robust joint estimates of pulsar timing
 and noise parameters using the full Tempo2 timing model.}
{During warm-up, \ptab{} learns how parameters vary together and
 uses that information to propose joint changes. For selected timing
 blocks, a preliminary test combines a
 quadratic approximation to the log-likelihood change with the prior to
 decide whether to recalculate the Tempo2 residuals. A second test uses
 the full likelihood to correct for the approximation and preserve the
 target posterior. Tests use EPTA DR2new and DR2full observations of
 PSR~J0030+0451.}
{In the 22-parameter DR2new fit, the central 90\% credible interval
 endpoints for all four timing parameters shifted by at most 0.054
 posterior standard deviations across sampling windows. At 160 states
 from eight chains, \ptab{} and an independent \ent{} evaluator returned
 identical log likelihoods and log priors at the recorded precision.
 In the 40-parameter benchmark on the DR2full dataset, two chains of
 600,000 iterations reached $\widehat R<1.01$ for every parameter.
 Each took approximately 2.85~h on one core. Together they used 0.2\%
 of the computing allocation of the reference \tnest{} run, which also
 computed the Bayesian evidence. The medians of the ten timing parameters
 agreed within 0.11 combined posterior standard deviations. The central
 68\% intervals from \ptab{} were 36--45\% wider than those from \tnest{}.
 Within the \ptab{} posterior, the central 68\% spin-down interval was
 44\% wider in the highest than in the lowest quartile of red-noise power
 at a period comparable to the observing span.}
{}
\maketitle

\section{Introduction}\label{sec:intro}
The extreme rotational stability of pulsars makes their beamed
emission appear as regular pulses at Earth. A sequence of these pulses
embeds information not only about the rotational properties of a
pulsar, but also any dynamical or propagation effects the pulses might
be subject to. Thus, a deterministic timing model can link a pulsar's
rotational phase to pulse arrival times at a telescope. The spin
frequency and its derivatives describe the star's rotation. The sky
position, proper motion and parallax introduce geometric delays as the
pulsar and Earth (or the Solar system barycentre; SSB) move, and for a
binary pulsar the orbital elements describe additional delays. A mean
dispersion measure (DM) accounts for the average frequency-dependent
delay through the ionised interstellar medium while radio-wave
scattering also introduces additional delays. A similar term accounts
for dispersion in the heliosphere. Fitting models to the pulse arrival
times referenced to high-precision terrestrial clocks provides a
`phase-connected' solution, with an unambiguous rotation count between
observations \citep[see][]{2004hpa..book.....L}. The differences
between measured and predicted arrival times are the timing residuals,
which are used to search for red noise, changes in DM, and other
signals such as those from gravitational waves crossing the line of
sight to the pulsar \citep{1978SvA....22...36S, 1979ApJ...234.1100D}.

The interpretation of the timing residuals depends on how well the
various processes contributing to them can be modelled.  This is
particularly important in searches for a nanohertz gravitational-wave
background (GWB), where much of the signal power lies at frequencies
at which other time-correlated processes also contribute substantially
to the residuals.  Rotational irregularities, pulse-shape variability, propagation
through plasma and instrumental noise all limit the precision of
pulsar timing \citep{2018CQGra..35m3001V,2026arXiv261109628C}.

An isotropic GWB gives rise to correlations between the timing
residuals of pairs of pulsars, whose dependence on their angular
separation on the sky is described by the Hellings--Downs correlation
function \citep{1983ApJ...265L..39H}. The measurement of these
correlations forms the basis of gravitational-wave searches with
pulsar timing arrays (PTAs) \citep{1990ApJ...361..300F}. However,
gravitational waves are not the only source of spatially correlated
timing residuals.  Using simulated PTA datasets,
\citet{2016MNRAS.455.4339T} demonstrated how inadequate modelling of
solar-wind dispersion, errors in the position of the SSB and
terrestrial time standards, and instrumental delays can give rise to
correlations between pulsars and compromise the detection of a GWB.

The consequences of inadequate noise modelling have since become
apparent in analyses of observational data.  In the Parkes Pulsar
Timing Array, a more detailed noise model removed the preference for
an additional uncorrelated common process when a
Hellings--Downs-correlated background was included
\citep{2023ApJ...951L...7R}. An apparent continuous-wave candidate in
the second International Pulsar Timing Array release lost support when
the analysis accounted for time-correlated noise in PSR~J1012+5307
\citep{2023MNRAS.521.5077F}. In NANOGrav data, customised chromatic
noise models changed the inferred achromatic red noise of individual
pulsars \citep{2024ApJ...972...49L}. Applying such models across the
array \citep{2026ApJ..1005...29L}, \citet{2026arXiv260628554A}
reported an approximately eightfold increase in the Bayes factor for
Hellings--Downs correlations and a factor of 3.2 increase in estimated
continuous-wave detection volume.  These examples motivate fitting
noise models to the observing span and radio-frequency coverage of
each pulsar
\citep{2022PASA...39...53T,2025A&A...699A.165C,2025MNRAS.536.1467M}.
The European Pulsar Timing Array (EPTA) adopted pulsar-specific noise
models for its second data release (DR2), which provides the timing
data for the benchmarks
\citep{2023A&A...678A..48E,2023A&A...678A..49E}.
In this article, we follow the naming convention of the EPTA dataset
paper. DR2new contains only data recorded with the EPTA's newer
backends that use coherent dedispersion and spans about 10.5~yr.
DR2full spans the full observing period of about 25~yr and also includes
data from older backends that used incoherent dedispersion
\citep{2016MNRAS.458.3341D}.

The timing solution and the noise model constrain one another. The
noise covariance sets the weight assigned to different patterns in the
residuals, while fitting the spin evolution can absorb part of a slow
variation that might otherwise be attributed to red noise or a
gravitational-wave signal. Bayesian inference propagates uncertainty
in the timing and noise models into estimates of the
gravitational-wave background \citep{2009MNRAS.395.1005V}. When the
residuals can be linearised about a reference solution, the timing
offsets can be integrated out analytically
\citep{2013MNRAS.428.1147V}. Representing correlated processes in a
Fourier basis makes the likelihood cheaper to evaluate
\citep{2013PhRvD..87j4021L,2014PhRvD..90j4012V}.

An explicit nonlinear fit recalculates the residuals as timing
parameters change. \citet{2014MNRAS.437.3004L} implemented joint
nonlinear timing and noise inference in \tnest{} using nested
sampling. Independently, \citet{2014MNRAS.440.1446V} used nonlinear
Bayesian fits to test the linear approximation and assess how physical
priors affect timing uncertainties. Linearised marginalisation and
explicit sampling thus provide two ways to account for uncertainty in
the timing solution. The choice depends on the adequacy of the linear
expansion and which timing parameters the analysis aims to constrain.

At the same time, the computational cost of a non-linear fit increases
with the number of TOAs, since each change in the timing model
parameters requires the residuals to be recalculated for the entire
dataset. The volume of pulsar timing data has grown well beyond that
envisaged in early studies. For example,
\citet[section~4.2]{2009MNRAS.395.1005V} assumed approximately 5,000
TOAs for a 20-pulsar array, a figure now approached by observations of
individual pulsars. The six pulsars analysed by
\citet{2015MNRAS.453.2576L} accounted for 5,508 TOAs in EPTA DR1
\citep{2016MNRAS.458.3341D}, rising to 22,053 TOAs in the subsequent
analysis by \citet{2021MNRAS.508.4970C}.  The 25 pulsars in EPTA DR2
account for 56,142 TOAs, with the number of TOAs for PSR~J0030+0451
alone increasing from 907 to 4,069 between the two data releases
\citep{2016MNRAS.458.3341D,2023A&A...678A..48E}.  The reference
\tnest{} analysis of this pulsar required nearly three million
likelihood evaluations and approximately 18 hours on 160 MPI ranks
(Section~\ref{sec:tncomparison}).

For a given timing and noise model, the practical question is
therefore how much computation is required to obtain reliable
posterior estimates of the pulsar timing and noise parameters. The
precision of these estimates must be assessed independently of the
stopping criterion of the sampler, for example by comparing credible
limits obtained from independent runs \citep{2019MNRAS.483.2044H}.

\ptab{} is a blocked Metropolis sampler for joint
timing and noise inference within a fixed model, combining
\texttt{Tempo2} residuals with covariance models constructed using
\ent{}. Proposals are made jointly for correlated parameters,
including those spanning the timing and noise models. For selected
timing blocks, \ptab{} uses delayed acceptance
\citep{10.1198/106186005X76983} to screen proposals before recalculating
the timing residuals. A second acceptance test
based on the full likelihood corrects for the approximation and
preserves the target posterior.  The evaluation uses the full EPTA DR2 dataset for
PSR~J0030+0451 to assess agreement between independent chains,
effective sample sizes and the stability of credible intervals, and to compare the posterior estimates and computational cost with those of
the reference \tnest{} analysis.

Sections~\ref{sec:bayes} and~\ref{sec:models} describe the statistical
framework and model components. Section~\ref{sec:sampling} describes
the sampler, and Section~\ref{sec:results} applies it to EPTA DR2
observations of PSR~J0030+0451. Section~\ref{sec:discussion} discusses
the implications for pulsar timing.

\section{Bayesian timing inference}\label{sec:bayes}
For a fixed model, \ptab{} targets the joint posterior of the timing
and noise parameters. The timing model predicts the arrival times, and
the noise model describes the expected scatter and correlations of the
residuals. These define the likelihood, which combines with the priors
to give the joint posterior. Integrating over the noise parameters
carries their uncertainty into the timing estimates. Selected timing
parameters can also be integrated out analytically, reducing the number
that the sampler must explore explicitly. The calculation below starts
from the joint posterior, then specifies the residual likelihood and
how linear and nonlinear timing parameters enter it.

\subsection{The joint posterior}
Let $D$ denote a set of $n$ measured arrival times and their observing
metadata. For a model $M$, $\theta$ denotes the deterministic timing
parameters and $\eta$ the noise parameters. Bayesian pulsar timing
fits these parameters jointly
\citep{2013MNRAS.428.1147V,2014MNRAS.437.3004L}. Bayes' theorem gives
\begin{equation}
 \begin{aligned}
 p(\theta,\eta\mid D,M)&=
 \frac{L(D\mid\theta,\eta,M)\,\pi(\theta,\eta\mid M)}{Z_M},\\
 Z_M&=\int L\pi\,d\theta\,d\eta.
 \end{aligned}
 \label{eq:bayes}
\end{equation}
For a fixed model, $Z_M$ is constant across parameter values, so
\ptab{} samples the posterior using the unnormalised density $L\pi$.

The timing posterior is obtained by integrating over the noise
parameters,
\begin{equation}
 p(\theta\mid D,M)=\int p(\theta,\eta\mid D,M)\,d\eta.
 \label{eq:marginal}
\end{equation}
A local Gaussian approximation shows how integrating over noise
affects the timing uncertainties. Partition the posterior precision matrix into timing and noise blocks
$H_{\theta\theta}$, $H_{\eta\eta}$ and $H_{\theta\eta}$. Completing
the square in the noise coordinates gives
\begin{equation}
 \operatorname{Cov}(\theta\mid D,M)\simeq
 \left(H_{\theta\theta}-H_{\theta\eta}H_{\eta\eta}^{-1}H_{\eta\theta}\right)^{-1}.
 \label{eq:schur}
\end{equation}
At the same expansion point, fixing the noise gives the conditional
covariance $H_{\theta\theta}^{-1}$. In this approximation, the off-diagonal blocks describe how
correlations with the noise parameters affect the timing uncertainties.

\subsection{The residual likelihood}
For predicted arrival times $\tau(\theta)$, define $ r=
t-\tau(\theta)$. Deterministic events, if included, are also
subtracted in forming $ r$. Assuming zero-mean Gaussian stochastic
contributions with covariance $C(\eta)$,
\begin{equation}
 \log L=-\frac12\left[ r^{T}C^{-1} r+\log|C|+n\log(2\pi)\right].
 \label{eq:likelihood}
\end{equation}
Increasing a noise amplitude reduces the residual quadratic form and
incurs a covariance-normalisation penalty. The likelihood includes
both effects.

If the correlated noise is represented by basis functions $F$ with Gaussian coefficients $a$ of covariance $\Phi$, the term $Fa$ has covariance $F\Phi F^{T}$. Integrating out
these coefficients gives
\begin{equation}
 C=N+F\Phi F^{T},\qquad \Sigma=\Phi^{-1}+F^{T}N^{-1}F,\qquad
 d=F^{T}N^{-1} r.
 \label{eq:lowrank}
\end{equation}
The Woodbury identity replaces $ r^{T}C^{-1} r$ by $ r^{T}N^{-1} r-
d^{T}\Sigma^{-1} d$. Together with the determinant lemma, this reduces
the calculation to the basis dimension when it is smaller than the
number of TOAs. Appendix~\ref{app:likelihood} gives the corresponding
determinant and linear-timing expressions. These are algebraic
identities for a chosen finite basis; they do not establish that the
chosen basis resolves every process in the data.

\subsection{Nonlinear and linear timing parameters}
A nonlinear evaluation changes the physical timing parameters and
recalculates the residuals. A linear calculation instead uses an
expansion about a reference state,
\begin{equation}
  r(\theta_0+\delta\theta) = r_0-M\delta\theta+O(\|\delta\theta\|^2),
  \qquad
  M_{ij}=\left.\frac{\partial\tau_i}{\partial\theta_j}\right|_{\theta_0}.
 \label{eq:linear}
\end{equation}
The accuracy of the linear expansion depends on the size of the
neglected terms across the region explored by the posterior. The
expansion can be more accurate when the posterior is concentrated
near the reference solution, as demonstrated in the simulated
timing analyses of \citet[Section~6]{2014MNRAS.437.3004L}.
Physical boundaries, weak constraints and curved degeneracies
require separate attention.

In the present calculation the varied timing parameters are evaluated
nonlinearly. An initial least-squares fit can define the reference
solution, but a proposed posterior state is not refitted before
evaluating its likelihood. The sampler can express a parameter as a scaled offset from its
reference value, $x_j=(\theta_j-\theta_{j,0})/s_j$. The physical prior must
then be transformed consistently, and the reference values and scales
must accompany any physical-unit posterior summary.

\section{Deterministic and stochastic model components}\label{sec:models}
The residual likelihood in Section~\ref{sec:bayes} depends on the
predicted arrival times and on the covariance of the residuals.
Backend white-noise terms describe measurement scatter and can include
correlations within an observing epoch. Noise correlated across epochs
can be achromatic or chromatic, depending on whether its amplitude
varies with observing radio frequency. Deterministic events change
the predicted arrival times through a specified waveform. The
following subsections describe how these terms enter the likelihood.

\subsection{Backend white noise}
For observing backend $b$, EFAC is the dimensionless factor $E_b$ that
rescales the reported TOA uncertainties. EQUAD is an extra uncorrelated
uncertainty $Q_b$ added in quadrature. TNEQUAD denotes the
\tnest{} convention, in which $Q_b^2$ is added after the EFAC rescaling
\citep{2014MNRAS.437.3004L}. ECORR is the rms amplitude $J_b$ of an
error shared by simultaneous sub-band TOAs from the same backend, with
independent errors in different epochs \citep{2015ApJ...813...65N}.
The resulting white-noise covariance is
\begin{equation}
 N_{ij}=\delta_{ij}\left(E_{b(i)}^2\sigma_i^2+Q_{b(i)}^2\right)
       +(U\mathcal J U^{T})_{ij},
 \label{eq:white}
\end{equation}
where $\sigma_i$ is the reported uncertainty of TOA $i$, $U$ assigns
sub-band measurements to epochs and $\mathcal J$ contains the ECORR
variances $J_b^2$. Comparisons between implementations must account for
conventions in which $E_b^2$ also multiplies the EQUAD variance.

EFAC and TNEQUAD can be difficult to separate when the formal TOA
uncertainties span a narrow range. Measurements within the same epoch
help constrain ECORR. Identifying the physical source of either additive
term requires information beyond the fit. In the PSR~J0030+0451 fits, the
white-noise model consists of EFAC and TNEQUAD for each backend.

\subsection{Achromatic and chromatic processes}
The noise basis uses sines and cosines at temporal frequencies
$f_k=k/T$ over the data span $T$. For a chromatic process, the basis functions
evaluated at TOA $i$ are multiplied by $(\nu_i/\nu_{\rm ref})^{-\chi}$, where $\nu_i$ is the
observing radio frequency and $\chi$ is the chromatic
index. Dispersion delays have $\chi=2$. The index for scattering
depends on the adopted model.

For the conventional achromatic red-noise amplitude $A$, the analysis uses the
one-sided residual power spectrum
\begin{equation}
 P(f)=\frac{A^2}{12\pi^2}f_{\rm yr}^{-3} \left(\frac{f}{f_{\rm
     yr}}\right)^{-\gamma}, \qquad f_{\rm yr}=1\,\mathrm{yr}^{-1}.
 \label{eq:psd}
\end{equation}
For unit-amplitude sine and cosine columns, each coefficient variance
is $P(f_k)\Delta f$, with $\Delta f=1/T$. The normalization of
chromatic amplitudes depends on whether they describe DM or a delay at
$\nu_{\rm ref}$ and must be specified independently. The upper
frequency cutoff is a modelling choice; adding many poorly constrained
coefficients can increase cost and change the allocation of power
between components.

Wide radio-frequency coverage helps identify a propagation law, and a
long observing span improves access to low temporal
frequencies. Several processes can still explain the same residual
structure.

\subsection{Deterministic events and instrumental offsets}
An exponentially recovering event has the form
\begin{equation}
 s_i=A_{ m e}\,\mathcal H(t_i-t_{ m e}) \exp\!\left[-\frac{t_i-t_{ m
       e}}{\tau_{ m e}}\right] \left(\frac{\nu_i}{\nu_{\rm
     ref}}\right)^{-\chi_{ m e}},
 \label{eq:event}
\end{equation}
with epoch $t_{ m e}$, positive recovery time $\tau_{ m e}$ and signed
delay amplitude $A_{ m e}$. An instrumental offset adds a constant delay to the TOAs
selected by its observing-system mask. The 44-parameter fit below
includes instrumental offsets. All fits exclude transient events.

\section{Inference with PTABlox}\label{sec:sampling}
Once the model components are specified, several parameters can
account for the same structure in the residuals. \ptab{} proposes
changes to such parameters together in a block. For selected timing
blocks, a preliminary test uses an approximate likelihood and the
prior to decide whether to recalculate the residuals. A second test
uses the full likelihood to correct for the approximation and preserve
the target posterior. The following subsections describe the block proposals and the two acceptance tests.

\subsection{Model evaluation and parameter blocks}
Tempo2 computes the residuals through libstempo, and \ent{} supplies
the noise components \citep{2006MNRAS.369..655H,2019ascl.soft12015E}.
For each timing evaluation, \ptab{} maps the trial vector to physical
parameters, sets them in Tempo2, computes the residuals and restores
the reference values. Restoring the reference values makes the calculation independent of
proposal order. The sampler stores the current parameter values and
their exact log likelihood separately.

\citet{2014PhRvD..90j4012V} developed Gibbs-inspired schemes for
pulsar timing in which groups of parameters are updated conditional on
the others. In a joint analysis of simulated LISA data,
\citet{2023PhRvD.107f3004L}
used blocked Metropolis--Hastings updates to fit gravitational-wave
sources and instrumental noise. In pulsar timing, spin parameters
and red noise can account for the same slow residual trends,
dispersion affects frequency-dependent residuals, and EFAC and
TNEQUAD can trade off against one another. Within-block
multivariate proposals address local correlations, while bridge blocks
include coordinates from more than one physical component. Random-scan
selection applies one such kernel per sampler iteration. If each fixed
kernel preserves the posterior and its selection weight is independent
of the current state, their mixture also preserves it.

For block $b$ with $d_b$ coordinates, the proposal mixture contains a
multivariate Gaussian increment with covariance $s_b^2 V_b$, a
Gaussian increment along one uniformly selected eigenvector of $V_b$,
and an isotropic Gaussian increment with a fixed scale. Optional wide
increments use a larger multiple of $V_b$. All increments are centred
on the retained state and leave coordinates outside the selected block
unchanged. For fixed covariance matrices, scales and mixture weights,
these proposals are symmetric. The eigenvector move changes a single
principal component, which can involve several physical parameters.

During warm-up, each block updates its proposal covariance from
the states recorded on visits to that block, including repeated states
after rejection. Recent acceptance rates guide the step-size updates.
The screen stays fixed, and the proposal covariances, scales and
selection weights remain fixed after warm-up.
The 22-parameter PSR~J0030+0451 fit used 50,000 warmup iterations and
included spin--red-noise and spin--dispersion
bridges. Appendix~\ref{app:run} gives the adaptation schedule and
proposal weights.

\subsection{The frozen timing screen}\label{sec:screen}
The screen estimates how the log likelihood changes as timing
parameters vary near a reference solution. It is constructed from the
full log likelihood $\ell(x)=\log L(D\mid x)$, with the parameter
vector $x=(z,\eta)$ comprising the scaled timing coordinates $z$ and
the noise coordinates $\eta$. Expanding about the reference vector
$x_\star=(z_\star,\eta_\star)$ gives
\begin{equation}
 \widetilde\ell(z)=\ell(x_\star)+g^T\delta z
 +\frac12\sum_{b\in\mathcal T} \delta z_b^T H_b\delta z_b, \qquad
 \delta z=z-z_\star,
 \label{eq:screen}
\end{equation}
where $\mathcal T$ is a disjoint partition of the timing coordinates,
$g$ is the timing gradient, and $H_b$ is a within-block Hessian of the
log likelihood at $x_\star$. Central finite differences of the exact
likelihood supply these derivatives. Cross derivatives between
distinct timing blocks are omitted. The reference noise state
$\eta_\star$ is held fixed during calibration, so
equation~\eqref{eq:screen} has no subsequent dependence on
$\eta$. Neither accepting a noise move nor adapting a proposal
recalibrates the screen. The reference point for calibration can differ from a chain's
initial parameter values.

The screen can use an indefinite Hessian. Calibration raises an error
if the exact likelihood is nonfinite at a point used to estimate the derivatives.
Appendix~\ref{app:run} gives the finite-difference steps, element
bounds and Hessian policy. In the 22-parameter fit, spin and
astrometric proposals use the screen. Dispersion, noise and bridge
proposals use exact updates.

\subsection{Delayed acceptance}
Let $p_0(x)$ denote the joint prior density, including the
transformation to sampling coordinates. Define the unnormalised exact
target $\Pi(x)=p_0(x)\exp[\ell(x)]$ and the screening target
$\widetilde\Pi(x)=p_0(x)\exp[\widetilde\ell(z)]$. For a proposed move
from $x$ to $y$, ordinary Metropolis--Hastings uses the ratio
$R=\Pi(y)q(x\mid y)/[\Pi(x)q(y\mid x)]$. Delayed acceptance factors
this ratio using $\widetilde\Pi$ \citep{10.1198/106186005X76983}:
\begin{align}
 \alpha_1(x,y)&=\min\!\left[1, \frac{\widetilde\Pi(y)q(x\mid
     y)}{\widetilde\Pi(x)q(y\mid
     x)}\right],\nonumber\\ \alpha_2(x,y)&=\min\!\left[1,
   \frac{\Pi(y)\widetilde\Pi(x)}{\Pi(x)\widetilde\Pi(y)}\right].
 \label{eq:da}
\end{align}
The first test uses the approximate likelihood and prior. Evaluating
the exact likelihood at $y$ is necessary only if the proposal passes
that test. The forward-to-reverse acceptance ratio is $R$, so the two
tests preserve the exact target for a fixed screen that is positive on
its support. The short
detailed-balance argument is given in Appendix~\ref{app:sampling}.

\ptab{} uses symmetric proposals, so the forward and reverse proposal densities cancel. Before sampling, \ptab{} calibrates the
screen at $x_\star$ and evaluates the prior and exact log likelihood
at the initial state. Proposal blocks may overlap, as in a
timing--noise bridge, while the timing blocks used to construct the
screen are disjoint. Each iteration proceeds as follows.
\begin{itemize}
\item Select a block with probability proportional to its fixed weight
  $w_b$. Draw a proposal $y$ from that block's mixture, keeping all
  coordinates outside the block at their current values. Reject $y$
  immediately if it lies outside the prior support.
\item For an exact block, evaluate the proposed log likelihood
  $\ell(y)$. Accept with probability $\min(1,R)$, where $R$ is the
  exact posterior density at $y$ divided by that at the current state
  $x$.
\item For a screened block, use the change in $\log
  p_0+\widetilde\ell$ to accept the proposal for full evaluation with
  probability $\alpha_1$ (equation~\ref{eq:da}). If it passes,
  evaluate $\ell(y)$ and use an independent uniform draw to accept
  with probability $\alpha_2$. This test corrects the estimated
  log-likelihood change by comparing it with the exact change.
\item Record the state after the acceptance decision and store its exact
  log likelihood. On rejection, including when the proposed exact
  log likelihood is nonfinite, record the current state again and
  keep its stored value. During
  warmup, use the retained state and acceptance outcome for scheduled
  updates to the selected block's proposal. Its settings stay fixed
  during production.
\end{itemize}

The approximation changes computational efficiency even when the
invariant distribution is unchanged. If its log-ratio error is large,
the first test may reject useful proposals or the second may reject
proposals that passed the screen. In particular, freezing the noise
state and omitting cross terms can make the screen inaccurate along
correlated posterior directions. The exact correction preserves the
target but cannot recover the movement lost through these
rejections. A reduction in exact evaluations is useful only insofar as
it improves the number of effective samples obtained for a given
runtime.

\section{Application to PSR J0030+0451}\label{sec:results}
The analysis of PSR~J0030+0451 assesses how reliably \ptab{} estimates spin
frequency, spin-down, dispersion measure and parallax when the noise
is fitted jointly. In Sections~\ref{sec:j0030setup}--\ref{sec:j0030cost},
the same DR2new observations are fitted with eight chains for
the 22-parameter model and four for the 44-parameter model. The latter also
varies position, proper motion, dispersion derivatives and instrumental
offsets. The results cover the posteriors, sampling
diagnostics, and computational cost of each fit. For the
comparison in Section~\ref{sec:tncomparison}, two \ptab{} chains sample a 40-parameter model on DR2full, matching the reference
\tnest{} analysis in the TOAs, sampled parameters, prior specifications,
and marginalisation over phase and jumps. The comparison covers the timing posteriors and the recorded computational costs.

\subsection{Data, model and sampling configuration}\label{sec:j0030setup}
The 22- and 44-parameter fits use the 3,347 DR2new TOAs for
PSR~J0030+0451. The 22-parameter fit varies spin frequency (F0),
spin-down (F1), dispersion measure (DM) and parallax (PX). The stochastic model
contains backend EFAC and TNEQUAD parameters for eight observing
systems and a ten-mode achromatic red process with amplitude and
spectral index. The resulting parameter space has dimension 22. The remaining deterministic timing parameters are fixed. The model
omits a marginalised linear timing component, stochastic DM variations,
ECORR, scattering, solar-wind noise and transients.

In the 22-parameter fit, the screen accounts for how spin frequency
and spin-down jointly affect the likelihood. Parallax is screened on
its own. Eight \ptab{} chains ran, four from moderately dispersed starts
and four from a wider distribution of starting values. Each chain
ran for 600,000 iterations. Discarding the first 50,000 stored states
leaves 550,001 per chain. Appendix~\ref{app:run} gives the run configuration.

For this fit, Table~\ref{tab:posterior} and Figure~\ref{fig:corner}
report the timing parameters as scaled offsets from the reference solution.

The 44-parameter fit uses the same DR2new observations and reference
timing file. Both fits adopt the DE440 Solar System ephemeris and
TT(BIPM2021) time standard. The larger fit varies ten spin, astrometric, and dispersion
parameters and 16 instrumental time offsets (JUMPs). It retains the
two white-noise parameters per observing system and uses 30 Fourier
frequencies for the achromatic red process. Each of the four chains ran for 600,000 iterations with fixed proposals. The final per-chain summaries
discard the first 20,000 stored states. The recorded reference values and scales convert the timing offsets
to physical units.

\subsection{Posterior distributions}
\begin{figure}\centering
\includegraphics[width=\columnwidth]{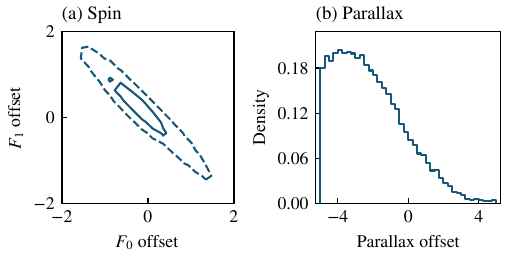}
\caption{Spin and parallax posteriors for the 22-parameter fit to
  PSR~J0030+0451. Each of the eight chains ran for 600,000 iterations.
  The panels show the pooled posterior after discarding the first
  50,000 stored states per chain. Solid and
  dashed contours denote approximately 68 and 95\% posterior mass,
  respectively. All timing axes use the fit's dimensionless
  offsets.}\label{fig:corner}
\end{figure}

Figure~\ref{fig:corner} shows the joint spin posterior and the
parallax marginal for the 22-parameter fit. The F0--F1 distribution
follows a narrow anticorrelated ridge, while the PX marginal is broad
and asymmetric. Joint proposals can follow the spin correlation
without requiring either coordinate to traverse it through a sequence
of independent moves. Table~\ref{tab:posterior} gives the median and
central 90\% interval of each selected parameter. Across the four
timing coordinates, the rank-normalised $\widehat R$ values
(defined below) are at
most 1.00113, and bulk ESS ranges from 3,246 for PX to 102,128 for
DM. The four timing parameters have substantially higher effective sample
sizes than the least well sampled white-noise parameter.

\begin{table}\centering\small
\caption{Selected J0030+0451 posterior summaries from eight
  chains. Intervals enclose the 5th to 95th percentiles. Timing
  quantities are dimensionless offsets. The additive-noise logarithm
  is $\log_{10}(Q/\mathrm{s})$.}\label{tab:posterior}
\setlength{\tabcolsep}{3pt}
\begin{tabular}{@{}lrrrr@{}}\hline
Parameter & Median & 90\% interval & Bulk ESS & Tail ESS\\\hline F0
offset & $-0.191$ & $[-1.011,\ 0.912]$ & 6,604 & 3,969\\ F1 offset &
$0.240$ & $[-0.856,\ 1.056]$ & 6,565 & 3,892\\ DM offset & $0.156$ &
$[-0.091,\ 0.403]$ & 102,128 & 125,104\\ PX offset & $-2.450$ &
$[-4.723,\ 1.506]$ & 3,246 & 2,206\\ $\log_{10}A_{\rm RN}$ & $-16.784$
& $[-19.669,\ -13.553]$ & 13,027 & 15,823\\ $\gamma_{\rm RN}$ &
$3.126$ & $[0.314,\ 6.563]$ & 15,932 &
21,658\\ \shortstack[l]{EFF.P217.1380\\$\log_{10}(Q/\mathrm{s})$} &
$-5.619$ & $[-8.268,\ -5.421]$ & 472 & 355\\\hline
\end{tabular}
\end{table}

The red-noise amplitude remains broadly distributed, spanning more
than six decades between the reported 5th and 95th percentiles. The
spectral index is likewise weakly constrained. Both intervals are conditional
on including red noise in the timing model.

\begin{figure}\centering
\includegraphics[width=\columnwidth]{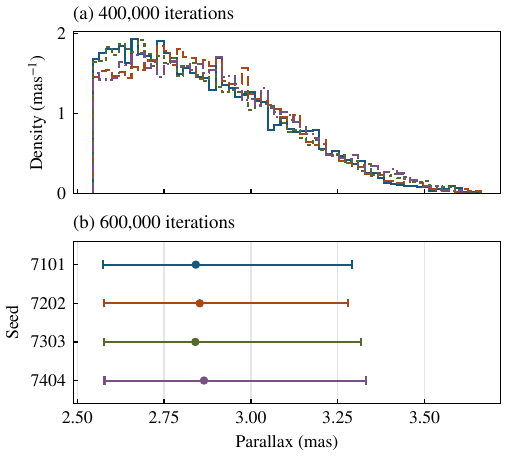}
\caption{Parallax in the 44-parameter fit after discarding the first
  20,000 stored states per chain. The top panel shows the marginals
  from the posterior draws through 400,000 iterations, with solid,
  dashed, dotted and dash-dotted lines for seeds 7101, 7202, 7303 and
  7404, respectively. The bottom panel shows the medians and central
  90\% intervals from the final summaries at 600,000
  iterations.}\label{fig:expandedparallax}
\end{figure}

In the 44-parameter fit, the four chain medians for parallax lie
between 2.840 and 2.865 mas. The lower endpoints of the central 90 per
cent intervals lie between 2.575 and 2.578 mas, and the upper endpoints
between 3.280 and 3.330 mas. The dispersion-measure medians range from
4.3282 to 4.3293~pc\,cm$^{-3}$. These ranges describe the variation
across chains when the additional timing parameters and instrumental
offsets are inferred jointly with the noise. Figure~\ref{fig:expandedparallax}
shows the parallax distributions at 400,000 iterations and the final
chain intervals at 600,000 iterations.

\subsection{Chain agreement and interval stability}
The Gelman--Rubin diagnostic compares variation within chains with
variation between chains. For equal-length chains of $n$ draws,
let $W$ be the mean within-chain sample variance and $B$ be $n$
times the sample variance of the chain means. The ratio is
\begin{equation}
 \widehat R = \sqrt{\frac{(n-1)W/n+B/n}{W}} .
\end{equation}
The reported diagnostic uses the rank-normalised split-chain version
\citep{2021BayAn..16..667V}. Each chain is split in half, and the pooled
draws are converted to normal scores using their ranks. The calculation
is repeated for the absolute deviations from the pooled median to
detect differences in spread, and the larger of the two ratios is
reported. Values near one indicate agreement among the chains.

The bulk and tail effective sample sizes (ESS) assess how well the
centre and tails of each marginal posterior are sampled
\citep{2021BayAn..16..667V}. In the 22-parameter fit, all four timing parameters had
$\widehat R<1.01$. The largest $\widehat R$ (1.0133) and the smallest
bulk and tail ESS (472 and 355) occurred for the white-noise parameter
$\log_{10}(Q/\mathrm{s})$ of backend EFF.P217.1380.

\begin{figure}\centering
\includegraphics[width=\columnwidth]{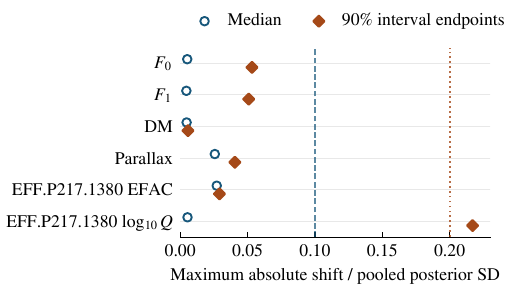}
\caption{Stability across sampling windows in the 22-parameter
  fit. The figure shows the four timing parameters and the parameters
  with the largest median and interval-endpoint shifts over the full
  fit. Each marker gives the largest absolute shift relative to the
  full retained sample. Vertical lines mark the adopted tolerances of
  0.10 pooled posterior standard deviations for medians (dashed) and
  0.20 for interval endpoints (dotted).}\label{fig:stability}
\end{figure}

The stability assessment used the first and last halves and the first
and last three quarters of the retained draws from each chain.
For each window, the assessment pooled draws across chains and compared the median and the endpoints of the central
90\% interval with those from the full retained sample.
Across all 22 parameters, the largest median shift was 0.027 pooled
posterior standard deviations. For the four timing parameters, the
interval endpoints shifted by at most 0.054 standard deviations.
The lower limit on $\log_{10}(Q/\mathrm{s})$ for EFF.P217.1380 was
more sensitive to the sampling window. Using the first half of each
chain shifted its 5th percentile by 0.217 standard deviations,
exceeding the adopted tolerance of 0.20 (Figure~\ref{fig:stability}).

The comparison also checks whether the two groups of four chains
agree despite their different starting distributions. Across all
parameters, the largest difference between the two groups' posterior
medians was 0.096 pooled standard deviations. Table~\ref{tab:diagnostics}
gives the full set of diagnostics. Re-evaluating the likelihood at
the final state of each chain reproduced its stored value.

Joint diagnostics for the 44-parameter fit use the individual draws
available through 400,000 iterations per chain.
Proper motion in ecliptic longitude had the largest $\widehat R$
(1.053). Two different instrumental offsets had the smallest bulk
ESS (73) and tail ESS (77). At 600,000 iterations, all four chains
reproduced their final log likelihood on re-evaluation. Only per-chain
summaries were available at that point, so the last assessment of
between-chain agreement uses the draws through 400,000 iterations.

\subsection{Recorded computational cost}\label{sec:j0030cost}
For the 22-parameter fit, the 600,000 iterations required
16,124--16,993~s and 490,235--508,291 exact likelihood evaluations per
chain, with one numerical-library thread. The preliminary screen
rejected 4.1--6.0\% of all proposals before a full likelihood
evaluation.

For the 44-parameter fit, the available cost records cover the final
200,000 iterations. These took
9,490--9,548~s and used 148,285--150,000 exact likelihood evaluations
per chain. The preliminary screen rejected 3.2--3.4\% of all
proposals in those segments. These counts quantify how often screening
avoided a full likelihood evaluation. Its effect on sampling efficiency
would require a matched run with screening disabled.

\subsection{Comparison with the reference \tnest{} analysis}\label{sec:tncomparison}
The benchmark uses the reference \tnest{} single-pulsar noise analysis
\citep{2023A&A...678A..49E} of PSR~J0030+0451 using DR2full \citep{2023A&A...678A..48E}. This benchmark
uses 4,069 TOAs, ten timing parameters, two white-noise parameters for
each of 14 observing systems, and two red-noise parameters. Both
analyses marginalise over phase and fitted jumps. The \ptab{} fit uses the timing coordinates and prior bounds of the
reference run. After accounting for the EFAC prior Jacobian, the
difference between the two log likelihoods varied by 0.53 across the
12 reference parameter vectors tested.

\begin{figure}\centering
\includegraphics[width=\columnwidth]{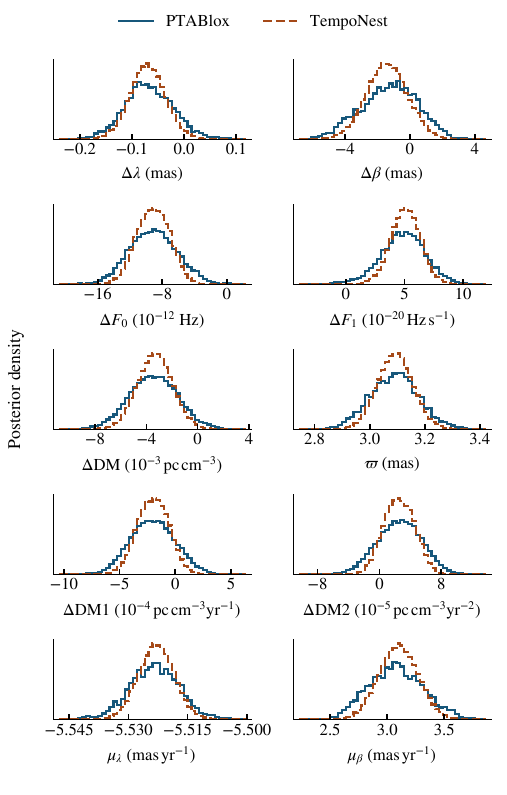}
\caption{Marginal posterior densities for the ten timing parameters of
  PSR~J0030+0451 in the DR2full comparison. In each panel, both
  analyses use the same bins and each density integrates to one. The
  $\Delta$ coordinates are offsets from the common reference timing
  solution.}\label{fig:tncomparison}
\end{figure}

In this fit, \ptab{} proposes changes to sky position and proper motion
together. The preliminary test includes the cross terms between the
four astrometric coordinates, allowing a position shift to compensate
for a proper-motion shift when estimating the change in log likelihood
(Appendix~\ref{app:calibration}). Two chains ran for 600,000 iterations each. Excluding the first
10,000 iterations and the initial state leaves 590,000 draws per chain
for comparison with 48,201 equal-weight
posterior draws from the reference \tnest{} run. Figure~\ref{fig:tncomparison} overlays
the timing marginals in physical units. The marginal medians agree
closely, and the central 68\% intervals from \ptab{} are 36--45\%
wider across the ten parameters (Table~\ref{tab:tncomparison}). For
example, the parallax medians and intervals are $3.092\,[3.000,3.178]$
mas for \ptab{} and $3.093\,[3.028,3.157]$ mas for \tnest{}. Monte
Carlo standard errors for the \ptab{} timing means range from 1.1 to
8.1\% of their respective posterior standard deviations.

\begin{table}\centering\small
\caption{Timing posterior comparison using the DR2full dataset. Median differences (\ptab{} minus \tnest{}) are divided by the
  two posterior standard deviations added in quadrature. Width ratios
  divide the \ptab{} central 68\% interval width by the \tnest{}
  width.}\label{tab:tncomparison}
\begin{tabular}{@{}lrr@{}}\hline
Parameter & Scaled median difference & Width ratio\\\hline ELONG & $
0.021$ & 1.356\\ ELAT & $ 0.105$ & 1.411\\ F0 & $-0.007$ & 1.439\\ F1
& $-0.083$ & 1.452\\ DM & $-0.055$ & 1.362\\ DM1 & $-0.019$ &
1.444\\ DM2 & $ 0.030$ & 1.442\\ PMELONG & $-0.055$ & 1.381\\ PMELAT &
$-0.096$ & 1.406\\ PX & $-0.011$ & 1.384\\\hline
\end{tabular}
\end{table}

The reference \tnest{} run made 2,981,892 likelihood calls in 63,447~s
using 160 MPI ranks. From the launch and completion timestamps and the recorded
sampling times, the estimated total runtime is 2.8--2.9~h per
single-core \ptab{} chain, including setup, warm-up and sampling
for the 600,000 iterations.

\section{Discussion}\label{sec:discussion}

The reliability of the physical quantities inferred from pulsar
timing observations depends critically on the modelling of the
stochastic processes present in the data. In the context of PTA
searches for gravitational waves, \citet{2024ApJS..273...23V}
demonstrated that inappropriate assumptions about the distribution
of noise parameters across the pulsar population can bias the
inferred properties of the gravitational-wave signal.
\citet{2025MNRAS.537L...1V} further demonstrated the importance of
accounting for uncertainty in the presence of individual noise
processes, rather than conditioning the analysis on a previously
selected noise model. The hierarchical modelling of spin noise
and DM variations in EPTA DR2 by \citet{2025MNRAS.537.3470G}
represents a further development in the statistical treatment
of these processes.

Similar considerations apply to the inference of the timing
parameters of individual pulsars, where the distinction between
deterministic and stochastic contributions to the timing residuals
is not always well constrained by the observations. Even for a
specified noise model, uncertainty in the properties of the
stochastic processes can have a considerable bearing on the
inferred timing solution. The following subsections examine this dependence for PSR~J0030+0451
and consider the computational
requirements of reliably sampling the joint timing and noise
posterior.

\subsection{How noise uncertainty enters a timing result}
The 40-parameter DR2full fit shows how uncertainty in spin-down
changes with red-noise power. For each posterior draw, the analysis evaluates the
red-noise power spectrum (equation~\ref{eq:psd}) at a period of
22~yr, approximately the observing span. The lowest and highest quarters of this distribution represent draws
with weaker and stronger long-period red noise. The
central 68\% interval for spin-down is 44\% wider in the high-power
quarter than in the low-power quarter. Ranking the two \ptab{} chains
separately gives increases of 36 and 51\%. The corresponding change in
the pooled spin-frequency interval is only 4\%. The uncertainty assigned
to a long-term trend thus matters much more for spin-down than for spin
frequency in this fit.

The same comparison in the reference \tnest{} draws gives a 13\%
increase in spin-down interval width. Both analyses find that the
spin-down precision depends on the power allowed at long periods.
For a derived quantity such as rotational energy loss, evaluating it
from the spin frequency and spin-down in each joint draw carries that
dependence into its uncertainty.

For DR2full, all ten \ptab{} timing medians agree with \tnest{}
within 0.11 combined posterior standard deviations, and the Monte
Carlo errors on the \ptab{} timing means are 1--8\% of their
posterior standard deviations. The central 68\% intervals from
\ptab{} are nevertheless 36--45\% wider
(Figure~\ref{fig:tncomparison}).

Differences of this magnitude in credible-interval widths are not
without precedent. In their analyses of the X-ray pulse profiles of
PSR~J0740+6620, \citet{2021ApJ...918L..28M} and
\citet{2024ApJ...974..295D} found that the credible intervals
obtained with MultiNest broadened considerably following more
extensive MCMC sampling. In the latter study, the width of the
68\% credible interval for the neutron-star radius increased by
31\%. In cosmological parameter estimation, 
\citet{2023MNRAS.521.1184L} also found systematically narrower
credible intervals from MultiNest than from PolyChord.
Tests using analytically tractable distributions have demonstrated
that MultiNest can underestimate posterior widths, depending on
the sampling configuration and the properties of the likelihood
\citep{2024OJAp....7E..79D}.

For PSR~J0030+0451, attributing the wider intervals to sampling
alone would require both codes to evaluate the same posterior.
Across 12 states from the 40-parameter reference run, the difference
between the \ptab{} and \tnest{} log likelihoods varied by 0.53
after accounting for the EFAC prior Jacobian
(Section~\ref{sec:tncomparison}). The two codes therefore assigned
different relative weights to at least some of the tested states.
How much this contributes to the interval widths remains unresolved.

A separate check of the 22-parameter DR2new fit compared likelihoods
and priors at the same timing and noise parameter values using \ptab{} and an independently
constructed, Tempo2-backed \ent{} model at 20 states from each of
the eight chains. The two evaluators returned identical
log likelihoods and log priors at the recorded precision for all
160 states.

\subsection{What the chains learned and how reliably they sampled}
During the 50,000 warm-up iterations of the 22-parameter fit, each
chain learned the covariance and step size of its block proposals.
All eight learned a proposal correlation between spin frequency and
spin-down of $-0.85$ to $-0.84$. A proposed increase in frequency
could thus be accompanied by a decrease in spin-down along the narrow
ridge in Figure~\ref{fig:corner}. The chains kept these proposals
fixed during production. After warm-up, the four timing medians from
the broadly dispersed starts agreed with those from the moderately
dispersed starts to within 0.025 pooled posterior standard deviations.

Stable medians alone give an incomplete picture when credible limits
are needed for a subsequent analysis. Although the central 90\% interval
for red-noise amplitude spans six decades, the 90\% interval endpoints
for all four timing parameters moved by at most 0.054 posterior
standard deviations across sampling windows. The lower limit on one
backend's EQUAD moved by 0.217 (Figure~\ref{fig:stability}). Thus the
same draws resolve the timing intervals more reproducibly than that
noise limit. The four chains of the 44-parameter fit varied 16
instrumental offsets and used frozen proposals. Proper motion in
ecliptic longitude and two offsets were the
slowest coordinates by the diagnostics at 400,000 iterations.
At 600,000 iterations the comparison uses the marginal estimates in
the four per-chain summaries.

\subsection{What delayed acceptance changed}
The quadratic surrogate was calibrated once at the reference timing
and noise solution. While warm-up changed the proposed steps, this
approximation stayed fixed as the chains explored different noise
levels. In the 22-parameter fit, only spin and astrometric proposals
used the screen. Of all proposals, 14\% reached it and 35\% of those
were rejected there, saving about five Tempo2 evaluations per 100
proposals. Of the proposals that passed, the full likelihood correction
rejected a further 43\%. This second decision uses the noise parameters
at the current draw and preserves the joint posterior even where the
surrogate poorly estimates the change in fit.

The DR2full fit illustrates why the cross terms matter for mixing.
The test compares both screens at six states from this fit. Each test move shifts sky position and proper motion together
by 1\% of the distance towards a common reference point (the late
median of one chain) and holds all other parameters fixed. An exact Metropolis step would accept all six
test moves. With a quadratic screen that omitted the cross terms
between these four coordinates, two moves had less than a 0.2\%
chance of passing both tests. Restoring those terms raised their
acceptance probabilities to 17 and 95\%, respectively. The other
four moves had acceptance probabilities above 94\% with either
screen. A preliminary test that misses this compensation can therefore
reject moves that an exact Metropolis step would accept. The exact
correction preserves the target posterior with either screen.

\subsection{Computational cost and parallelism}
On DR2full (4,069 TOAs), each of the two 600,000-iteration
\ptab{} chains required approximately 2.85~h on a single core.
The reference \tnest{} analysis took 17.6~h across 160 MPI ranks,
approximately six times the runtime of an individual \ptab{} chain.
The two \ptab{} chains used 5.7 core-hours in total, approximately
0.2\% of the 2,820 rank-hours allocated to the reference \tnest{} run.
The \ptab{} total covers the 600,000 iterations per chain described in
Section~\ref{sec:tncomparison}, whilst the
\tnest{} allocation covers its complete posterior and evidence
calculation. A comparison of computational efficiency at a given
level of Monte Carlo precision would require timing both analyses
using a common likelihood.

The 22-parameter DR2new fit gives a complete budget for a new
fixed-model fit. Each of the eight 22-parameter chains took
4.5--4.7~h including warm-up, for a total of 36.8 chain-hours.
Independent chains can use separate cores, so additional cores can
both shorten the elapsed time and supply independent estimates of
the quantities of interest. Here the pooled draws yielded bulk
effective sample sizes of about 6,600 for spin frequency and
spin-down, alongside direct checks on the stability of their intervals.

\subsection{Implications for individual pulsars}
The spin-down result for PSR~J0030+0451 shows how uncertainty in
long-period noise propagates into a physical measurement. The same
approach can be used to assess uncertainties in distance inferred
from timing parallax, or in the masses inferred from binary timing.
In a nearly edge-on binary, the Shapiro delay constrains the
companion mass and orbital inclination. Together with the Keplerian
mass function, these determine the pulsar mass. For PSR~J0740+6620,
\citet{2021ApJ...915L..12F} averaged over three models of DM variations
when deriving the masses and inclination.

For such a system, \ptab{} can sample the orbital parameters and noise
parameters jointly for each adopted model of DM variations. This
propagates uncertainty in the propagation delays and measurement noise
into the mass and inclination estimates. The reduced cost of repeated
Tempo2 evaluations makes it more practical to run independent chains
for each noise model and check how sensitive the inferred masses and
inclination are to that choice.

\section{Conclusions}

\ptab{} is a blocked Metropolis sampler for the
joint inference of non-linear pulsar timing and stochastic noise
parameters within a fixed model. By exploiting the covariance
structure of the timing solution and using delayed acceptance to
avoid unnecessary evaluations of the timing residuals, \ptab{}
reduces the computational demands of such analyses whilst retaining
the full non-linear timing model and likelihood.

For the EPTA DR2full observations of PSR~J0030+0451, two
single-core chains satisfied the convergence criterion of
$\widehat{R}<1.01$ for all 40 parameters after 600,000 iterations,
each requiring approximately 2.85~h for those iterations. Together, these chains used approximately 0.2\%
of the computational resources allocated to the reference
\tnest{} analysis. The posterior medians of all ten timing
parameters agree within 0.11 combined posterior standard deviations,
although the central 68\% credible intervals obtained with
\ptab{} are 36--45\% wider. Whilst differences between the
likelihood implementations preclude attributing this discrepancy
to the sampling algorithms alone, these results illustrate the
importance of assessing how precisely the chains estimate both the
location and the width of the timing posterior.

The computational cost of obtaining a posterior distribution is
only one consideration in assessing the performance of a sampler.
Of equal importance is the precision with which the quantities
of scientific interest can be estimated from that distribution.
In the 22-parameter analysis, independent chains initialised over
different regions of parameter space yielded consistent timing
solutions, with the endpoints of the timing credible intervals
stable to within 0.054 posterior standard deviations across
sampling windows. The same diagnostics identified a noise
parameter for which the corresponding credible limit was less
well determined. The ability to distinguish between these cases
is particularly valuable in pulsar timing, where the parameters
of scientific interest may constitute only a small fraction of
those sampled.

The analysis of PSR~J0030+0451 also demonstrates the physical
importance of retaining the covariances between the timing and
noise parameters. The uncertainty in spin-down depends strongly
on the red-noise power at periods comparable to the observing
span, with a 44\% increase in the width of its credible interval
between the lower and upper quartiles of that power. Such
dependencies are relevant not only to the timing parameters
themselves, but also to the uncertainties assigned to physical
quantities derived from them, including rotational energy loss,
pulsar distances and, in binary systems, neutron-star masses.

As pulsar timing datasets grow in both size and complexity,
there is considerable value in being able to undertake repeated
non-linear timing analyses without recourse to large computing
allocations. The relatively modest computational requirements
of \ptab{} permit independent chains to be run as a matter of
routine, allowing the reproducibility of posterior estimates
to be established and the dependence of the timing solution on
the adopted noise model to be investigated. Potential applications include
studies of individual pulsars and the characterisation of pulsars
used in gravitational-wave experiments.

\begin{acknowledgements}
I acknowledge the financial support provided under the European
Union’s H2020 ERC Consolidator Grant “Binary Massive Black Hole
Astrophysics” (B Massive, Grant Agreement: 818691) and the European
Union Advanced Grant “PINGU” (Grant Agreement: 101142079). I also
thank Davide Gerosa and Alberto Sesana for discussions related to the
posterior widths of \ptab{} when compared to those derived from
\texttt{MultiNest}. 

\ptab{} relies on ArviZ \citep{2019JOSS....4.1143K} for the $\hat{R}$
estimation and the libstempo wrapper for
tempo2 \footnote{\url{https://github.com/vallis/libstempo}}.  The
article bibliography was managed with \cite{2017JOSS....2..222G}.
%%%%%%%%%%%%%%%%%%%%%%%%%%%%%%%%%%%%%%%%%%%%%%%%%%
\end{acknowledgements}

\section*{Data and code availability}

The \ptab{} source code is available at
\url{https://github.com/golamshaifullah/ptablox}.

The public EPTA DR2 timing data and pulsar ephemerides are available in the
version 2.1 Zenodo release \citep{10.5281/zenodo.8300645} at
\url{https://doi.org/10.5281/zenodo.8300645}. The published single-pulsar
noise-model products \citep{2023A&A...678A..49E} are available at
\url{https://doi.org/10.5281/zenodo.8025019}.

\bibliographystyle{macros/bibtex/aa}
\bibliography{bibliography}

\begin{appendix}
\section{Likelihood algebra and timing marginalisation}
\label{app:likelihood}

Analytical marginalisation over the Gaussian noise coefficients,
assuming a normalised Gaussian prior, allows the likelihood to be
evaluated in the lower-dimensional space spanned by the noise basis.
The timing residuals retain their full non-linear dependence on the
timing model parameters.

For positive-definite matrices $N$ and $\Phi$, application of the
Woodbury identity and the matrix determinant lemma to the covariance
matrix in equation~\eqref{eq:lowrank} gives
\begin{align}
 C^{-1} &= N^{-1}-N^{-1}F\Sigma^{-1}F^{T}N^{-1},\\
 |C| &= |N|\,|\Phi|\,|\Sigma|.
\end{align}
Substituting these expressions into equation~\eqref{eq:likelihood},
the result is
\begin{equation}
 \log L=-\tfrac12\left[
 \begin{aligned}
 &r^TN^{-1}r-d^T\Sigma^{-1}d\\
 &+\log|N|+\log|\Phi|+\log|\Sigma|+n\log(2\pi)
 \end{aligned}
 \right].
\end{equation}
In practice, the quadratic forms can be evaluated using Cholesky
factorisations without explicitly constructing the matrix inverses.
Particular care is required in evaluating the likelihood when the
two quadratic terms are large and nearly equal.

Consider now a subset of timing parameters for which the linear
approximation is adopted. Writing the corresponding parameter
offsets as $\epsilon$, the residual vector becomes $r-M\epsilon$,
where $M$ is the associated design matrix. Assuming that $M$ has
full column rank, define
\begin{equation}
 A=M^TC^{-1}M,\qquad
 \widehat{\epsilon}=A^{-1}M^TC^{-1}r.
\end{equation}
Completing the square gives
\begin{align}
 (r-M\epsilon)^TC^{-1}(r-M\epsilon)
 &= (\epsilon-\widehat{\epsilon})^TA
    (\epsilon-\widehat{\epsilon})+r^TPr,\\
 P &= C^{-1}-C^{-1}MA^{-1}M^TC^{-1}.
\end{align}
Marginalising over $\epsilon$ with an improper uniform prior yields
a likelihood proportional to
\begin{equation}
 L_{\mathrm{marg}}\propto
 |C|^{-1/2}|A|^{-1/2}
 \exp\left(-\tfrac12 r^TPr\right).
\end{equation}
The arbitrary normalisation of the uniform prior cancels in
posterior ratios for this fixed model.

To examine the effect of marginalising over the noise parameters
on the uncertainties in the timing solution, consider a local
quadratic approximation to the joint log-posterior. Let $u$ and $v$
denote displacements from the reference solution in the timing
and noise parameter spaces, respectively. The quadratic form in
the posterior exponent can be written as
\begin{align}
 Q(u,v)
 &= u^TH_{\theta\theta}u
    +2u^TH_{\theta\eta}v
    +v^TH_{\eta\eta}v\nonumber\\
 &= (v+Bu)^TH_{\eta\eta}(v+Bu)+u^TSu,
\end{align}
where
\begin{align}
 B &= H_{\eta\eta}^{-1}H_{\eta\theta},\\
 S &= H_{\theta\theta}
      -H_{\theta\eta}H_{\eta\eta}^{-1}H_{\eta\theta}.
\end{align}
Integration over the noise coordinates then gives
equation~\eqref{eq:schur}. For a positive-definite joint Hessian,
the matrix
$H_{\theta\eta}H_{\eta\eta}^{-1}H_{\eta\theta}$
is positive semidefinite. It follows that the marginal timing
covariance, $S^{-1}$, is at least as large, in the positive
semidefinite sense, as the conditional timing covariance,
$H_{\theta\theta}^{-1}$. Fixing the noise parameters therefore
neglects a contribution to the timing uncertainties arising from
the covariances between the timing and noise parameters.

This result holds within the local Gaussian approximation to the
posterior for a specified model and prior. It does not establish
a corresponding ordering of credible-interval widths for
strongly non-Gaussian posterior distributions.

\section{Detailed balance for delayed acceptance}
\label{app:sampling}

The delayed-acceptance transition satisfies detailed balance with
respect to the target posterior, provided that the screening function
is fixed and positive on the support of the posterior and that the
appropriate forward and reverse proposal densities are used.

Let $a$ and $b$ denote the untruncated acceptance ratios for the
first and second stages of equation~\eqref{eq:da}, respectively,
such that $ab=R$, where $R$ is the usual Metropolis--Hastings
ratio. The identity
$\min(1,a)/\min(1,a^{-1})=a$ gives
\begin{equation}
 \frac{\alpha_1(x,y)\alpha_2(x,y)}
 {\alpha_1(y,x)\alpha_2(y,x)}=R.
\end{equation}
Substitution of the Metropolis--Hastings ratio establishes detailed
balance. Furthermore, for a given proposal,
\begin{equation}
 \min(1,a)\min(1,b)\leq\min(1,ab).
\end{equation}
For a given proposal, delayed acceptance accepts at most as often
as the corresponding exact Metropolis--Hastings transition. The
potential computational saving comes from evaluating fewer proposals
with the full likelihood. Adaptation of either the screening function or the
proposal distribution during production requires additional
conditions to establish the validity of the resulting sampler.

\section{PSR~J0030+0451 run configuration and supporting diagnostics}
\label{app:run}

\subsection{DR2new analysis}

Eight independent chains were used for the 22-parameter analysis,
with random number seeds 7101, 7202, 7303, 7404, 7505, 7606,
7707 and 7808. The first four chains were initialised using the
moderately dispersed starting distribution and the remaining
four using the more broadly dispersed distribution.

The observing systems are
\texttt{EFF.P200.1380}, \texttt{EFF.P217.1380},
\texttt{EFF.PS110.2487}, \texttt{JBO.ROACH.1520},
\texttt{LEAP.1396}, \texttt{NRT.NUPPI.1484},
\texttt{NRT.NUPPI.1854} and \texttt{WSRT.P2.1380}.
An EFAC and a TNEQUAD parameter were included for each backend.

The default mixture weights for the adaptive multivariate,
single-eigenvector and fixed proposal components were 0.55,
0.35 and 0.10, respectively. For the dispersion block, the
corresponding weights were 0.30, 0.15 and 0.10, with a weight
of 0.45 assigned to the wide proposal component. For the
spin-dispersion bridge, these weights were 0.45, 0.20, 0.05
and 0.30, respectively. The scale factors of the wide proposal
components were 5 for the dispersion block and 3 for the
spin--dispersion bridge.

Proposal adaptation was restricted to the first 50,000
iterations of each chain. The proposal covariance was estimated
over a window of 2,000 iterations and updated at intervals of
50 iterations, with a covariance shrinkage coefficient of 0.15.
The proposal distributions were subsequently held fixed
throughout production sampling.

The relative probabilities with which the individual blocks
were selected are given in Table~\ref{tab:blocks}. At each
iteration, a block was drawn from the normalised distribution
of block-selection weights. An iteration thus corresponds to
a single proposal drawn from this mixture, rather than a
complete sweep through the parameter space.

Each of the eight chains required 4.5--4.7~h on a single core,
including warm-up, giving a total computational cost of
36.8 core-hours.

\subsection{Quadratic calibration and Hessian construction}
\label{app:calibration}

The screen uses central finite differences to estimate the gradient
and Hessian in the scaled timing coordinates. Let $e_j$ denote the $j$th coordinate vector,
$h_j$ the corresponding finite-difference step, and
$\ell_\star=\ell(x_\star)$ the value of the likelihood
quantity at the reference solution. Holding the remaining
coordinates fixed, the finite differences give
\begin{align}
 g_j &=
 \frac{\ell(x_\star+h_je_j)-\ell(x_\star-h_je_j)}
 {2h_j},\\
 H_{jj} &=
 \frac{\ell(x_\star+h_je_j)-2\ell_\star
 +\ell(x_\star-h_je_j)}{h_j^2}.
\end{align}
For two distinct coordinates $j$ and $k$ belonging to the same
block, the corresponding off-diagonal Hessian element is
\begin{equation}
 H_{jk}=
 \frac{\ell_{++}-\ell_{+-}-\ell_{-+}+\ell_{--}}
 {4h_jh_k},
\end{equation}
where
$\ell_{ab}=\ell(x_\star+a h_je_j+b h_ke_k)$
for $a,b\in\{-1,1\}$.

For the 22-parameter fit, the calibration uses a finite-difference step of
$h_j=0.05$ for all timing coordinates and restricts the
individual Hessian elements to the interval
$[-10^{12},10^{12}]$. The full Hessian is retained within the
two-dimensional spin block, whilst DM and PX constitute
separate one-dimensional blocks. Calibration therefore requires
13 evaluations of the exact likelihood, including the evaluation
at the reference solution. The quadratic approximation is
constructed before sampling and remains fixed throughout
the calculation.

For the 40-parameter \tnest{} comparison, the screen retains all
mixed derivatives within each timing block, including those coupling
position and proper motion. Both fits omit derivatives between blocks
and apply the same second-stage acceptance rule.

\subsection{Proposal covariance and warm-up adaptation}
\label{app:adaptation}

For each block of dimension $d$, a rolling history of the
most recent 2,000 retained block states is maintained during
sampling. Covariance updates are attempted every 50 visits
to the block, provided that at least $\max(20,5d)$ states
are available and the chain remains within the warm-up period.
These counts refer to visits to an individual block, whereas
the 50,000-iteration warm-up is defined in terms of the total
number of random-scan iterations.

Let $\widehat V$ denote the sample covariance of the stored
states. To regularise the covariance estimate, the sampler constructs
\begin{equation}
 V^{(0)}=(1-\lambda)\widehat V
 +\lambda\operatorname{diag}
 \left[\max(\widehat V_{jj},\epsilon)\right]
 +\epsilon I,
\end{equation}
where $\lambda=0.15$ and $\epsilon=10^{-8}$.
An eigendecomposition of $V^{(0)}$ is then performed, with
eigenvalues smaller than $\epsilon$ replaced by $\epsilon$
to obtain the regularised proposal covariance $V$. This
regularisation is applied independently of the likelihood
Hessian used in equation~\eqref{eq:screen}.

Before an empirical covariance estimate becomes available,
the multivariate proposal is constructed using the identity
matrix and the initial absolute proposal scale. Upon the
first covariance estimate, the scale multipliers for the
multivariate and single-eigenvector proposals are initialised
to $2.38/\sqrt{d}$ and 2.38, respectively.

For a single-eigenvector proposal, a unit eigenvector $v_j$
of $V$ is selected with uniform probability, and the proposed
displacement is
\begin{equation}
 \Delta x=s_{\rm eig}\sqrt{\lambda_j}\,u\,v_j,
 \qquad u\sim\mathcal N(0,1),
\end{equation}
where $\lambda_j$ is the eigenvalue associated with $v_j$.
The fixed isotropic proposal retains its initial scale
throughout sampling, whilst the optional wide proposal
component uses the prescribed scaling of the empirical
covariance.

The scale multipliers of the adaptive proposal components
are updated separately according to
\begin{equation}
 \log s\leftarrow\log s+\zeta_k(\bar a-a_\star),
 \qquad
 \zeta_k=\min\{0.25,\max(0.02,k^{-0.6})\},
\end{equation}
where $k$ is the number of scale updates, $\bar a$ is the
empirical acceptance fraction and $a_\star$ is the target
acceptance fraction. The empirical fraction is calculated
from the most recent 100 final acceptance decisions for
the corresponding proposal component, or from the available
decisions when fewer than 100 have been recorded. At least
ten decisions are required before an update is performed.
The resulting scale multipliers are restricted to the
interval $[10^{-6},10]$.

A target acceptance fraction of 0.44 is adopted for the
single-eigenvector proposals. For the multivariate proposals,
the corresponding targets are 0.44 for one-dimensional
blocks, 0.35 for the remaining timing, white-noise and
red-noise blocks, and 0.25 for the spin--dispersion bridge.
The spin--red-noise bridge uses a target of 0.35.

Both the proposal covariance matrices and the associated
scale multipliers are held fixed following warm-up.
Although the histories may continue to be recorded during
production, they do not enter the construction of subsequent
proposals. Differential-evolution proposals have zero weight
in the analyses reported here.

\begin{table}[htbp]
\centering
\small
\caption{Relative block-selection weights and likelihood
evaluation schemes adopted for the 22-parameter analysis.
The white-noise weight applies independently to each of the
eight backends. The sum of the weights is 15.7.}
\label{tab:blocks}
\begin{tabular}{@{}lrl@{}}
\hline
Block & Weight & Likelihood treatment\\
\hline
Spin (F0, F1)                    & 1.50 & Delayed acceptance\\
Dispersion (DM)                  & 3.00 & Exact\\
Astrometry (PX)                  & 0.75 & Delayed acceptance\\
White noise (per backend)        & 1.00 & Exact\\
Red noise                        & 0.75 & Exact\\
Spin--red-noise bridge           & 0.20 & Exact\\
Spin--dispersion bridge          & 1.50 & Exact\\
\hline
\end{tabular}
\end{table}

\begin{table*}[t]
\centering
\small
\caption{Summary of the convergence and posterior stability
diagnostics for the eight chains in the 22-parameter analysis.
SD denotes the pooled posterior standard deviation of the
parameter under consideration. The thresholds are those
adopted in the assessment of these runs and are not intended
as general criteria for posterior convergence.}
\label{tab:diagnostics}
\begin{tabular}{@{}lrrl@{}}
\hline
Statistic & Value & Criterion & Result\\
\hline
Maximum $\widehat R$
 & 1.01329 & $<1.05$ & Pass\\
Preferred maximum $\widehat R$
 & 1.01329 & $<1.01$ & Fail\\
Minimum bulk ESS (all parameters)
 & 471.53 & $>100$ & Pass\\
Minimum tail ESS (all parameters)
 & 355.38 & $>100$ & Pass\\
Minimum bulk ESS (selected parameters)
 & 3245.85 & $>400$ & Pass\\
Minimum tail ESS (selected parameters)
 & 2206.03 & $>200$ & Pass\\
Maximum median shift / SD
 & 0.02711 & $<0.10$ & Pass\\
Maximum interval-endpoint shift / SD
 & 0.21698 & $<0.20$ & Fail\\
Maximum initialisation-group median difference / SD
 & 0.09612 & $<0.20$ & Pass\\
Maximum initialisation-group Wasserstein distance / SD
 & 0.09126 & $<0.20$ & Pass\\
Maximum chain-median dispersion / SD
 & 0.20233 & $<0.50$ & Pass\\
\hline
\end{tabular}
\end{table*}

%%%%%%%%%%%%%%%%%%%%%%%%%%%%%%%%%%%%%%%%%%%%%%%%%%

% Don't change these lines
\end{appendix}
\end{document}